\documentclass[11pt,a4paper]{article}

\usepackage[margin=2.5cm]{geometry}
\usepackage[T1]{fontenc}
\usepackage{lmodern}
\usepackage{microtype}
\usepackage{amsmath,amssymb,amsthm,mathtools}
\usepackage{graphicx}
\graphicspath{{figures/}{./}}
\usepackage{booktabs}
\usepackage{array}
\usepackage{xcolor}
\usepackage{algorithm}
\usepackage{algpseudocode}
\usepackage[numbers,sort&compress]{natbib}
\usepackage[colorlinks=true,linkcolor=blue!50!black,citecolor=blue!50!black,urlcolor=blue!50!black]{hyperref}
\usepackage[capitalise,noabbrev]{cleveref}
\newcommand{\numepsExample}{4.5\times10^{-14}}
\newcommand{\numitExample}{35}
\newcommand{\numrestAmp}{0.7182}
\newcommand{\numrestAmpSim}{0.7182}
\newcommand{\numrestSpread}{8.9\times10^{-15}}

\newcommand{\numslopeExp}{1.49}
\newcommand{\numslopeRandom}{1.00}

\newcommand{\numepsGauss}{2.3\times10^{-12}}
\newcommand{\numitGauss}{1995}
\newcommand{\numgaussMin}{1.1\times10^{-15}}
\newcommand{\numepsRandFull}{1.2\times10^{-12}}
\newcommand{\numitRandFull}{1023}
\newcommand{\numepsMax}{2.3\times10^{-12}}
\newcommand{\nummaxRy}{9}
\newcommand{\nummaxH}{45}
\newcommand{\nummaxCtrl}{9}

\newcommand{\ket}[1]{\lvert #1\rangle}

\newcommand{\braket}[2]{\langle #1\vert #2\rangle}
\newcommand{\proj}[1]{\lvert #1\rangle\!\langle #1\rvert}
\newcommand{\norm}[1]{\lVert #1\rVert}
\newcommand{\bigO}{\mathcal{O}}
\newcommand{\tbigO}{\widetilde{\mathcal{O}}}
\newcommand{\pop}{\operatorname{pop}}
\DeclareMathOperator{\asin}{arcsin}

\theoremstyle{plain}
\newtheorem{theorem}{Theorem}
\newtheorem{lemma}{Lemma}
\newtheorem{proposition}{Proposition}
\newtheorem{corollary}{Corollary}
\theoremstyle{remark}
\newtheorem{remark}{Remark}
\crefname{lemma}{Lemma}{Lemmas}
\crefname{proposition}{Proposition}{Propositions}
\crefname{theorem}{Theorem}{Theorems}
\crefname{corollary}{Corollary}{Corollaries}

\title{State preparation by Grover-type amplification\\ in dimension-reducing Hilbert spaces}
\author{Fengyu Xu\thanks{Email: \texttt{xufengyu0218@163.com}}}
\date{\today}

\begin{document}
\maketitle

\begin{abstract}
We study a sequential method for preparing $n$-qubit states of the form ``a few prescribed amplitudes on $|0\rangle,\dots,|K{-}1\rangle$ followed by a uniform tail''.
Starting from the uniform superposition, the method amplifies the basis states $|0\rangle,|1\rangle,\dots$ one after another, each time with Grover-type iterations that live in the subspace spanned by the basis states that have not been processed yet; the states already processed are orthogonal to that subspace and are left untouched.
The technical obstacle is that these iterations require the reflection about the uniform superposition over the \emph{suffix} $\{k,\dots,N{-}1\}$, $N=2^n$, which is not a Hadamard sandwich.
We give an explicit, ancilla-free circuit for this reflection with $\bigO(n^2)$ elementary gates \emph{per iteration}, obtained from a uniform-range state preparation and a global bit flip, and we make each step land \emph{exactly} on its target amplitude by replacing only the last Grover iteration with a phase-matched one.
Each step amplifies its basis state only to the prescribed amplitude, not to unit amplitude, so a step costs far fewer than $\sqrt N$ iterations when the target is comparable to the uniform amplitude.
We prove that the total number of iterations is at most $K+\frac{\pi}{4}N\sqrt{\ln(1/w)}$, where $w$ is the weight of the uniform tail, so that the total gate count is $\bigO\bigl(n^2(K+N\sqrt{\ln(1/w)})\bigr)$.
This is tight up to constants ($\Theta(N^{3/2})$ for exponentially decaying targets) and is $\tbigO(N)$ when the amplitudes have polynomial dynamic range; for $K$ amplitudes boosted by at most a factor $r$ over the uniform background the iteration count is $\bigO(K(1+r))$, independent of $N$.
The circuit is deterministic and consists of two parametrised modules (an oracle and a diffuser) executed in classically controlled loops, and every prefix of the chain is itself a valid state of the same family.
Gate-level simulations up to $n=10$ reproduce the prescribed states with errors below $3\times10^{-12}$.
We do not claim an asymptotic advantage over the optimal generic state-preparation circuits; we discuss in which regimes the construction is competitive and what remains open.
\end{abstract}

\section{Introduction}\label{sec:intro}

Preparing a prescribed $n$-qubit state $\ket{\psi}=U\ket{0^n}$ is a basic subroutine of quantum simulation, quantum linear algebra, amplitude estimation and quantum machine learning.
For a \emph{generic} state, $\Omega(2^n)$ gates are unavoidable, and constructions meeting this order are known.
Uniformly controlled rotations \cite{mottonen2005,bergholm2005} give circuits with about $2^{n+1}$ CNOT gates and no ancilla (see also \cite{mottonen2004,shende2006}), which Plesch and Brukner reduced to roughly $\frac{23}{24}2^n$ \cite{plesch2011}; see also \cite{iten2016}.
The circuit \emph{depth} of generic state preparation is $\Theta(2^n/n)$ without ancillas \cite{sun2023} and can be brought down to $\Theta(n)$ at the price of exponentially many ancillary qubits \cite{zhang2022,sun2023}.

Structured states can be prepared much more cheaply.
Distributions with efficiently computable partial integrals admit polynomial-size circuits \cite{grover2002creating}, sparse states with $d$ non-zero amplitudes can be loaded with $\bigO(nd)$ CNOT gates \cite{gleinig2021}, and uniform superpositions over $\{0,\dots,M-1\}$ for arbitrary $M$ need only polylogarithmically many gates and no ancilla \cite{shukla2024}.
Closely related is a compression-based route: the classical data are first represented as a matrix product state and the circuit is built from that representation, which has been developed for functions, images and other structured data \cite{green2026encoding} and extended to optimised disentangling circuits \cite{green2025schmidt}.
Related engineering efforts parallelise the preparation over segments \cite{butterworth2026qmerge} and demonstrate it on trapped-ion hardware \cite{butterworth2026hardware}.
A different line of work uses \emph{amplitude amplification} \cite{grover1996,brassard2002}:
Grover showed how search can be turned into a tool to synthesise superpositions \cite{grover2000synthesis}, and Soklakov and Schack prepared arbitrary states to a given fidelity with Grover operators built from oracles for the bits of the amplitudes, at the cost of auxiliary qubits and a probabilistic stage \cite{soklakov2006,soklakov2004}.
Grover-search reductions are also used in unitary synthesis \cite{rosenthal2026}.
Finally, variational approaches avoid explicit constructions but are exposed to barren plateaus \cite{mcclean2018}.

\paragraph{This work.}
We consider a \emph{sequential, index-by-index} use of Grover iterations.
Starting from $\ket{s_0}=H^{\otimes n}\ket{0^n}$ we amplify $\ket{0}$ to a prescribed amplitude (not to $100\%$).
Then $\ket{0}$ is orthogonal to the span of the remaining basis states $\mathcal H_1=\operatorname{span}\{\ket{1},\dots,\ket{N-1}\}$, and the next target $\ket{1}$ is amplified by Grover iterations \emph{inside} $\mathcal H_1$; and so on in the nested spaces $\mathcal H_0\supset\mathcal H_1\supset\cdots$ (hence ``dimension-reducing'').
The oracle for $\ket{k}$ is trivial.
The diffuser, however, must reflect about $\ket{s_k}\propto\sum_{j\ge k}\ket{j}$, and this state is no longer produced from $\ket{0^n}$ by a layer of Hadamard gates.
Our contributions are:
\begin{enumerate}
\item An explicit circuit $A_k$ with $A_k\ket{0^n}=\ket{s_k}$, hence the reflection $A_k(I-2\proj{0^n})A_k^\dagger$, with at most $n-1$ rotations and $n$ multi-controlled Hadamard blocks, i.e.\ $\bigO(n^2)$ elementary gates (given linear-size multi-controlled gates) and no ancilla (\cref{sec:reflection}).
\item An exact (zero-failure) partial amplification: $m$ standard Grover iterations followed by one iteration with tuned phases land on any prescribed amplitude (\cref{sec:step}).
\item The complete algorithm, its correctness proof, and the fact that every prefix of the chain is itself a solution of a smaller instance (\cref{sec:algorithm}).
\item A complexity analysis: total number of iterations $T\le K+\frac{\pi}{4}N\sqrt{\ln(1/w)}$, tight up to constants, $\tbigO(N)$ for polynomial dynamic range and $\bigO(K(1+r))$ when $K$ amplitudes are boosted by at most a factor $r$ over the uniform amplitude; the total gate count is $\bigO(n^2)$ times the number of iterations (\cref{sec:complexity}).
\item Gate-level simulations up to $n=10$ (\cref{sec:simulation}).
\end{enumerate}
We state plainly what the method does \emph{not} do: for dense generic targets its gate count is $\tbigO(N)$ with a polylogarithmic ($\operatorname{poly}(n)$) overhead, i.e.\ larger by a factor polynomial in $n$ than the best known generic circuits, and it is sequential (\cref{sec:limitations}).
Its potential lies elsewhere (\cref{sec:properties,sec:outlook}).

\section{The method}\label{sec:method}

\subsection{Problem and notation}\label{sec:notation}
Let $N=2^n$ and let $\ket{j}$, $0\le j<N$, be the computational basis, with qubit $q$ carrying bit $q$ of $j$ (qubit $0$ is the least significant).
Given $K\in\{1,\dots,N-1\}$, complex numbers $t_0,\dots,t_{K-1}\neq 0$ and the tail weight $w=1-\sum_{j<K}|t_j|^2>0$, the target is
\begin{equation}\label{eq:target}
\ket{\Psi_t}=\sum_{j<K}t_j\ket{j}+\sqrt{\frac{w}{N-K}}\sum_{j=K}^{N-1}\ket{j}.
\end{equation}
Every state can be written in this form with $K=N-1$ (for states with non-zero amplitudes; the last amplitude is then fixed by normalisation up to a global phase).
We write
\begin{equation}
\ket{s_k}=\frac{1}{\sqrt{N-k}}\sum_{j=k}^{N-1}\ket{j},\qquad
\theta_k=\asin\frac{1}{\sqrt{N-k}},\qquad
\mathcal H_k=\operatorname{span}\{\ket{k},\dots,\ket{N-1}\}.
\end{equation}
For a unit vector $\ket{v}$ and $\phi\in\mathbb R$ let
$P_v(\phi)=I-(1-e^{i\phi})\proj{v}$ (a \emph{phase reflection}; $P_v(\pi)=I-2\proj{v}$).
Throughout, $S_k(\varphi)=P_{\ket{k}}(\varphi)$ is the oracle phase on $\ket{k}$ and $R_k(\phi)=P_{\ket{s_k}}(\phi)$ is the diffuser phase on $\ket{s_k}$.

\subsection{Nested subspaces and the chain}\label{sec:chain}
Suppose the current state is
\begin{equation}\label{eq:invariant}
\ket{\Phi_k}=\sum_{j<k}\alpha_j\ket{j}+c_k\ket{s_k}.
\end{equation}
Both $S_k(\varphi)$ and $R_k(\phi)$ act as the identity on $\ket{j}$ for $j<k$, because these vectors are orthogonal to $\ket{k}$ and to $\ket{s_k}$.
Hence the already processed components $\alpha_j\ket{j}$ are never touched, and the iterations act on $c_k\ket{s_k}$ only.
Moreover both operators leave the two-dimensional plane $\Pi_k=\operatorname{span}\{\ket{s_{k+1}},\ket{k}\}$ invariant, and
\begin{equation}\label{eq:sk}
\ket{s_k}=\cos\theta_k\,\ket{s_{k+1}}+\sin\theta_k\,\ket{k}.
\end{equation}
Writing $\ket{\psi(a)}=\cos a\ket{s_{k+1}}+\sin a\ket{k}$, we have $\ket{s_k}=\ket{\psi(\theta_k)}$, and the remainder after the step is again proportional to $\ket{s_{k+1}}$, which restores the form \eqref{eq:invariant} with $k\to k+1$.
\begin{remark}[sign of the diffuser]
The usual diffuser $2\proj{s}-I$ multiplies every vector orthogonal to $\ket{s}$ by $-1$.
In the nested setting this would flip the sign of all processed components at every iteration and scramble their relative phase to the active part.
We therefore use $R_k(\pi)=I-2\proj{s_k}=-(2\proj{s_k}-I)$ on $\mathcal H_k$, which is the identity on $\mathcal H_k^\perp$.
\end{remark}

\subsection{The reflection about the suffix state}\label{sec:reflection}
Let $S_0(\phi)=P_{\ket{0^n}}(\phi)$. If $A_k$ is any unitary with $A_k\ket{0^n}=\ket{s_k}$ then
\begin{equation}\label{eq:Rk}
R_k(\phi)=A_k\,S_0(\phi)\,A_k^\dagger .
\end{equation}
$S_0(\phi)$ is an $X$-conjugated $(n{-}1)$-controlled phase gate.
It remains to construct $A_k$.

\begin{lemma}[uniform range state]\label{lem:range}
For $1\le M\le N$ let $V_M$ be the circuit produced by \cref{alg:range}. Then $V_M\ket{0^n}=M^{-1/2}\sum_{j=0}^{M-1}\ket{j}$.
\end{lemma}
\begin{proof}
If $M=2^p$, step 5 applies $H^{\otimes p}$ to qubits $0,\dots,p-1$, giving the uniform superposition over $\{0,\dots,2^p-1\}$.
Otherwise write $M=2^p+M'$ with $0<M'<2^p$.
The rotation $R_y(\beta)$ with $\sin^2(\beta/2)=M'/M$ maps qubit $p$ to $\sqrt{2^p/M}\ket{0}+\sqrt{M'/M}\ket{1}$.
In the sector $q_p=0$ the controlled $H^{\otimes p}$ produces the uniform superposition over $\{0,\dots,2^p-1\}$ with amplitude $\sqrt{2^p/M}\cdot2^{-p/2}=M^{-1/2}$.
In the sector $q_p=1$ the lower qubits are still $\ket{0^p}$, and the recursion on $M'$, controlled on $q_p=1$, produces the uniform superposition over $2^p+\{0,\dots,M'-1\}$ with amplitude $\sqrt{M'/M}\cdot M'^{-1/2}=M^{-1/2}$ (induction on the number of ones of $M$). The two sectors do not interact because every gate is controlled on $q_p$.
\end{proof}

\begin{algorithm}[t]
\caption{Circuit $V_M$ (uniform superposition over $\{0,\dots,M-1\}$)}\label{alg:range}
\begin{algorithmic}[1]
\Require $1\le M\le N=2^n$
\State \textbf{if} $M=N$ \textbf{then} apply $H$ to all qubits; \textbf{return}
\State $C\gets\emptyset$ (set of control conditions, initially none); $r\gets M$
\While{$r>0$}
  \State $p\gets\lfloor\log_2 r\rfloor$; $r'\gets r-2^p$
  \If{$r'=0$} apply $H$ to qubits $0,\dots,p-1$ controlled on $C$; \textbf{break}
  \EndIf
  \State apply $R_y(\beta)$, $\sin^2(\beta/2)=r'/r$, to qubit $p$ controlled on $C$
  \State apply $H$ to qubits $0,\dots,p-1$ controlled on $C\cup\{q_p=0\}$
  \State $C\gets C\cup\{q_p=1\}$; $r\gets r'$
\EndWhile
\end{algorithmic}
\end{algorithm}

The uniform superposition over $\{0,\dots,M-1\}$ for arbitrary $M$ was constructed before \cite{shukla2024}; \cref{alg:range} is of the same flavour and is included to keep the paper self-contained.
The step that is specific to our setting is the following observation: the bitwise complement $x\mapsto N-1-x$ maps $\{0,\dots,M-1\}$ onto $\{N-M,\dots,N-1\}$.

\begin{lemma}[suffix state]\label{lem:suffix}
$A_k:=X^{\otimes n}V_{N-k}$ satisfies $A_k\ket{0^n}=\ket{s_k}$. Moreover $A_k$ consists of at most $n-1$ rotations $R_y$, at most $n$ blocks of the form ``$H^{\otimes p}$ controlled on at most $n-1$ qubit conditions'', with at most $n(n-1)/2$ Hadamards in total, and $n$ gates $X$.
\end{lemma}
\begin{proof}
The first claim follows from \cref{lem:range} and the complement map.
Let $\nu=\pop(N-k)$ be the number of ones of $M=N-k$.
\Cref{alg:range} executes one loop iteration per one of $M$: all but the last contain one rotation and one block, the last contains one block.
Hence there are $\nu-1\le n-1$ rotations and $\nu\le n$ blocks, the block belonging to the one at position $p$ acting on $p$ qubits, so at most $\sum_{p=1}^{n-1}p=n(n-1)/2$ Hadamards. The condition set $C$ grows by one element per iteration, so at most $n-1$ conditions occur.
\end{proof}

\begin{figure}[t]
\centering
\includegraphics[width=0.92\linewidth]{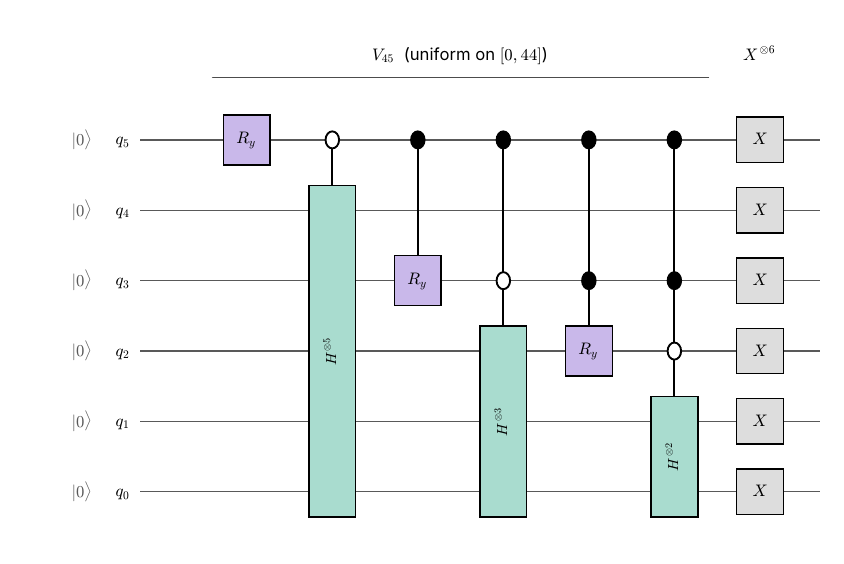}
\caption{The circuit $V_M$ of \cref{alg:range} for $n=6$, $M=45=101101_2$, followed by the bit-flip layer that turns it into $A_k$ with $N-k=45$. Filled (open) dots are controls on $\ket{1}$ ($\ket{0}$). Each purple box is a rotation $R_y$ conditioned on the higher qubits being $1$ at the set bits of $M$; each green block is a Hadamard layer on all lower qubits, conditioned on the same prefix and on the current qubit being $0$. The last set bit ($2^0$) needs no gate.}
\label{fig:circuit}
\end{figure}

\Cref{fig:circuit} shows $V_{45}$ for $n=6$.
For $n=10$ the worst case $M=1023$ ($k=1$) has $9$ rotations, $45$ Hadamards in $9$ non-empty blocks, and $10$ gates $X$, i.e.\ $64$ gates before decomposing the controls.

\subsubsection*{Cost in elementary gates}
A $c$-controlled single-qubit gate can be compiled into $\bigO(c)$ one- and two-qubit gates without ancillas \cite{dasilva2022}; the classical construction of \cite{barenco1995} gives $\bigO(c^2)$.
A controlled $H^{\otimes p}$ block with a common control pattern needs only one multi-controlled gate: since $H=R_y(\pi/4)\,Z\,R_y(-\pi/4)$ exactly, the block equals $R_y(\pi/4)^{\otimes p}\,(\text{controlled-}Z^{\otimes p})\,R_y(-\pi/4)^{\otimes p}$, and controlled-$Z^{\otimes p}$ is a CNOT ladder computing the parity of the $p$ qubits into one of them, one multi-controlled $Z$, and the inverse ladder.
Each block therefore costs $\bigO(p)+\bigO(n)=\bigO(n)$ gates, and
\begin{equation}\label{eq:Ak-cost}
\text{gates}(A_k)=\bigO(n^2)\qquad(\text{with the classical }\bigO(c^2)\text{ control decomposition: }\bigO(n^3)).
\end{equation}

\subsection{One step: exact partial amplification}\label{sec:step}
Define the iteration
\begin{equation}
Q_k(\phi,\varphi)=R_k(\phi)\,S_k(\varphi).
\end{equation}

\begin{proposition}[geometry]\label{prop:geometry}
(i) $Q_k(\pi,\pi)\ket{\psi(a)}=-\ket{\psi(a+2\theta_k)}$.
(ii) For arbitrary phases and every unit vector $\ket{\chi}\in\Pi_k$,
$|\braket{k}{Q_k(\phi,\varphi)\chi}|\le|\braket{k}{\chi}|+2\sin\theta_k$.
Consequently any sequence of $m$ iterations (with arbitrary phases) starting from $\ket{s_k}$ has $|\langle k|\cdot\rangle|\le(2m+1)\sin\theta_k$, and reaching a relative amplitude $\tau$ on $\ket{k}$ needs at least $m\ge\frac12(\tau\sqrt{N-k}-1)$ iterations.
\end{proposition}
\begin{proof}
(i) $S_k(\pi)$ reflects $\ket{k}$, i.e.\ maps $\ket{\psi(a)}\mapsto\ket{\psi(-a)}$; the reflection about $\ket{s_k}=\ket{\psi(\theta_k)}$ maps $\ket{\psi(b)}\mapsto\ket{\psi(2\theta_k-b)}$, and $R_k(\pi)$ is minus this reflection. (ii) $S_k$ preserves $|\braket{k}{\chi}|$, and $|\braket{k}{R_k(\phi)\chi'}|\le|\braket{k}{\chi'}|+|1-e^{i\phi}|\,|\braket{k}{s_k}|\,|\braket{s_k}{\chi'}|\le|\braket{k}{\chi'}|+2\sin\theta_k$.
\end{proof}
Part (ii) is the usual optimality of amplitude amplification, restated for our family of iterations; it shows that phases cannot replace iterations: they tune \emph{how far} one iteration rotates (up to a maximum), not how many are needed.

\begin{figure}[t]
\centering
\includegraphics[width=0.55\linewidth]{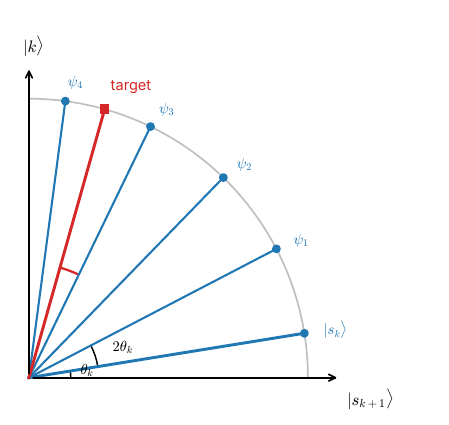}
\caption{Geometry in the plane $\Pi_k$ (the angle $\theta_k$ is exaggerated). Each standard iteration rotates by $2\theta_k$: $\psi_j=\psi(a_j)$ is the state after $j$ iterations, $\psi_0=\ket{s_k}$. The target (red square) lies between $\psi_3$ and $\psi_4$: after $m=3$ standard iterations a single phase-tuned iteration (red arc) lands exactly on it (\cref{prop:tuning}).}
\label{fig:geometry}
\end{figure}

\begin{proposition}[exact tuning]\label{prop:tuning}
Let $m\ge0$, $a_m=(2m+1)\theta_k<\pi/2$, and let $\chi=\psi(a_m)$ be the state after $m$ standard iterations (up to a sign).
The set of values $\{|\langle k|Q_k(\phi,\varphi)\chi\rangle|:\phi,\varphi\in\mathbb R\}$ is the closed interval $[L,U]$ with
\begin{equation}
L=\begin{cases}0,&m=0\\ \sin a_{m-1},&m\ge1\end{cases},\qquad
U=\begin{cases}\sin(a_m+2\theta_k),&a_m+2\theta_k\le\pi/2\\ 1,&\text{otherwise.}\end{cases}
\end{equation}
Hence one phase-tuned iteration reaches every relative amplitude $\tau\in[L,U]$ exactly.
\end{proposition}
\begin{proof}
Write $a=a_m$, $\theta=\theta_k$. In the basis $(\ket{s_{k+1}},\ket{k})$ we have $\ket{s_k}=(\cos\theta,\sin\theta)$, $\ket{s_k^\perp}=(-\sin\theta,\cos\theta)$ and $S_k(\varphi)\chi=(\cos a,e^{i\varphi}\sin a)=p\ket{s_k}+q\ket{s_k^\perp}$ with
$p=\cos\theta\cos a+\sin\theta\sin a\,e^{i\varphi}$ and $q=-\sin\theta\cos a+\cos\theta\sin a\,e^{i\varphi}$.
$R_k(\phi)$ multiplies the $\ket{s_k}$ component by $e^{i\phi}$, so $\langle k|Q_k\chi\rangle=e^{i\phi}p\sin\theta+q\cos\theta$.
For fixed $\varphi$, as $\phi$ varies the modulus takes every value between $\bigl||q|\cos\theta-|p|\sin\theta\bigr|$ and $|q|\cos\theta+|p|\sin\theta$. With $|p|=\cos\gamma$, $|q|=\sin\gamma$, $\gamma\in[0,\pi/2]$, this is the interval $[|\sin(\gamma-\theta)|,\sin(\gamma+\theta)]$.
As $\varphi$ varies, $|p|^2$ runs continuously from $\cos^2(a-\theta)$ (at $\varphi=0$) to $\cos^2(a+\theta)$ (at $\varphi=\pi$), so $\gamma$ runs over $[a-\theta,\gamma_{\max}]$ with $\gamma_{\max}=a+\theta$ if $a+\theta\le\pi/2$ and $\pi-a-\theta$ otherwise.
The image of the torus $(\phi,\varphi)$ under the continuous map is connected, hence an interval, whose endpoints are the extremes of $\sin(\gamma+\theta)$ and of $|\sin(\gamma-\theta)|$ over this range of $\gamma$.
The maximum of $\sin(\gamma+\theta)$ is $\sin(a+2\theta)$ if $a+2\theta\le\pi/2$ and $1$ otherwise (then $\gamma+\theta=\pi/2$ is attained).
The minimum of $|\sin(\gamma-\theta)|$ is $0$ if $\theta\in[a-\theta,\gamma_{\max}]$, i.e.\ for $m=0$, and $\sin(a-2\theta)=\sin a_{m-1}$ for $m\ge1$.
\end{proof}
\begin{corollary}[the rule \eqref{eq:mk} is always feasible]\label{cor:feasible}
Let $\tau_k\in(0,1)$ and let $m_k$ be given by \eqref{eq:mk}. Then $\tau_k\in[L,U]$ for $m=m_k$; so there are phases $(\phi_k,\varphi_k)$ for which the iteration $Q_k(\phi_k,\varphi_k)$ applied after $m_k$ standard iterations gives $|\langle k|\cdot\rangle|=\tau_k$ exactly.
\end{corollary}
\begin{proof}
Put $x=\asin\tau_k/(2\theta_k)$. If $m_k\ge1$ then $|m_k-(x-1)|\le\frac12$, which gives $a_{m_k}\le\asin\tau_k\le a_{m_k}+2\theta_k$, hence $\sin a_{m_k-1}\le\tau_k\le U$. If $m_k=0$ then $x<\frac32$, i.e.\ $\asin\tau_k<3\theta_k=a_0+2\theta_k$, and $L=0$.
\end{proof}
Proposition~\ref{prop:tuning} contains the classical idea of amplitude amplification with arbitrary phases \cite{hoyer2000,long2001} (see also \cite{yoder2014}); because the dynamics is two-dimensional, a single tuned iteration suffices.
\Cref{fig:geometry} illustrates the geometry. The phases are found by scanning $\phi$ and solving for $\varphi$ in closed form (Appendix~\ref{app:phases}).
Each step $k$ thus consists of $m_k$ standard iterations followed by one tuned iteration, where
\begin{equation}\label{eq:mk}
m_k=\max\Bigl\{0,\operatorname{round}\Bigl(\frac{\asin\tau_k}{2\theta_k}-1\Bigr)\Bigr\},\qquad
\tau_k=\frac{|t_k|}{\sqrt{W_k}},\qquad W_k=w+\sum_{j=k}^{K-1}|t_j|^2 .
\end{equation}
For orientation: in the example of \cref{sec:simulation}, the first target needs $\sqrt N|t_0|=\sqrt{200}=14.14$; seven plain Grover iterations would give $\sqrt N\sin(15\theta_0)=14.46$ (an error of $2.2\%$), whereas six plain iterations plus one tuned iteration give $14.14$ to machine precision.

\subsection{The algorithm and its correctness}\label{sec:algorithm}

\begin{algorithm}[t]
\caption{Mirror chain: preparation of $\ket{\Psi_t}$}\label{alg:chain}
\begin{algorithmic}[1]
\Require $n$, $K$, targets $t_0,\dots,t_{K-1}$, tail weight $w=1-\sum|t_j|^2$
\State \textbf{classical planning:} compute $W_k$ from \eqref{eq:mk} by a reversed cumulative sum; for $k=0,\dots,K-1$ determine $m_k$, the tuned phases $(\phi_k,\varphi_k)$ (\cref{prop:tuning}, Appendix~\ref{app:phases}), and the complex coefficient of the active part in the plane model
\State prepare $\ket{s_0}=H^{\otimes n}\ket{0^n}$
\For{$k=0,\dots,K-1$}
  \State \textbf{repeat} $m_k$ times: $Q_k(\pi,\pi)$ \Comment{oracle $S_k(\pi)$, diffuser $A_kS_0(\pi)A_k^\dagger$}
  \State apply $Q_k(\phi_k,\varphi_k)$ \Comment{same two modules, different phases}
\EndFor
\State \textbf{align phases:} for $j<K$ apply $P_{\ket{j}}(\delta_j)$ with $\delta_j$ from the planning stage
\end{algorithmic}
\end{algorithm}

\begin{theorem}[correctness]\label{thm:correct}
In exact arithmetic \cref{alg:chain} prepares $e^{i\gamma}\ket{\Psi_t}$ for some global phase $\gamma$. After step $k$ the state has the form \eqref{eq:invariant} with $|\alpha_j|=|t_j|$ for $j\le k$ and $|c_{k+1}|^2=W_{k+1}$.
\end{theorem}
\begin{proof}
Induction on $k$ with the invariant \eqref{eq:invariant}, $|c_k|^2=W_k$ ($W_0=1$). The step acts on $c_k\ket{s_k}\in\Pi_k$ only (\cref{sec:chain}); by the choice of $(m_k,\phi_k,\varphi_k)$ (\cref{cor:feasible}) the output is $c_k(\alpha'\ket{k}+\beta'\ket{s_{k+1}})$ with $|\alpha'|=\tau_k$.
Then $|c_k\alpha'|^2=W_k\tau_k^2=|t_k|^2$ and $|c_k\beta'|^2=W_k(1-\tau_k^2)=W_k-|t_k|^2=W_{k+1}$.
After $K$ steps $|c_K|^2=W_K=w$, so the tail has amplitude $\sqrt{w/(N-K)}$.
The final diagonal phases are chosen so that $\arg\alpha_j=\arg c_K+\arg t_j$; the planning stage computes all complex coefficients in the two-dimensional plane model, which involves only $2\times2$ matrices.
\end{proof}

\begin{corollary}[truncation is exact]\label{cor:truncation}
For every $k\le K$, the state after the first $k$ steps, followed by the phase-alignment layer of the truncated instance, is $e^{i\gamma}\ket{\Psi_{t'}}$, the solution of the smaller instance $t'=(t_0,\dots,t_{k-1})$ with tail weight $W_k$. (The alignment phases are computed from the same plane-model data.)
\end{corollary}

\subsection*{Two modules and a classical controller}
At fixed $n$, \cref{alg:chain} uses \emph{only} two parametrised quantum modules: the oracle $S(k,\varphi)$, a phase on $\ket{k}$, and the diffuser $D(k,\phi)=A_kS_0(\phi)A_k^\dagger$.
The module $D$ is a fixed template of $n-1$ rotation slots and $n$ Hadamard-block slots; the integer $M=N-k$ selects which slots are active, their rotation angles and their control patterns (every gate may be controlled on \emph{all} higher qubits being equal to the corresponding bits of $M$, which is equivalent to the circuit of \cref{alg:range} because the skipped qubits are still in $\ket 0$ in the branch where the gate acts), and the circuit is run in a loop whose length $m_k+1$ and whose last two phases are numbers produced by the classical planner.
The description of the whole program is $\bigO(n^2)$ gates plus $K$ tuples $(k,m_k,\phi_k,\varphi_k)$, to be compared with $2^n-1$ rotation angles in the standard multiplexed-rotation construction.
This reduces program size and lets the same hardware module be reused; it does \emph{not} reduce the executed depth (\cref{sec:complexity}).

\section{Computational complexity}\label{sec:complexity}

Let $T=\sum_{k<K}(m_k+1)$ be the total number of iterations and $\Lambda=\ln(1/w)$.

\begin{theorem}[number of iterations]\label{thm:iter}
$T\le K+\frac{\pi}{4}\,N\sqrt{\Lambda}.$
\end{theorem}
\begin{proof}
Since $W_{k+1}=W_k(1-\tau_k^2)$, telescoping gives $\prod_k(1-\tau_k^2)=w$, hence $\sum_k\tau_k^2\le\sum_k-\ln(1-\tau_k^2)=\Lambda$.
By \eqref{eq:mk}, $\asin\tau\le\frac\pi2\tau$ and $\theta_k\ge(N-k)^{-1/2}$ we get $m_k\le\frac{\pi}{4}\tau_k\sqrt{N-k}$.
Cauchy--Schwarz gives $\sum_k\tau_k\sqrt{N-k}\le\sqrt{\Lambda}\,\bigl(\sum_{k<K}(N-k)\bigr)^{1/2}\le N\sqrt\Lambda$.
\end{proof}

\begin{corollary}[regimes]\label{cor:regimes}
(a) If $w\ge N^{-c}$ (polynomial dynamic range) then $T=\bigO(N\sqrt{c\log N})=\tbigO(N)$; in general $T=\bigO(N^{3/2})$.
(b) If $w\ge\frac12$ and $r_k=\sqrt N|t_k|$ is the amplitude boost of $\ket{k}$ over the uniform amplitude, then $m_k\le\frac{\pi}{2\sqrt2}r_k$ and $T\le K+1.12\sum_{k<K}r_k$; for $K$ states boosted by at most $r$ this is $\bigO(K(1+r))$, \emph{independent of} $N$.
\end{corollary}
\begin{proof}
(a) is \cref{thm:iter} with $\Lambda\le c\ln N$, and with $\tau_k\le1$ in $m_k\le\frac\pi4\tau_k\sqrt{N-k}$. (b) $W_k\ge w\ge\frac12$ gives $\tau_k\le\sqrt2|t_k|$.
\end{proof}

\begin{remark}[why not $N\times\sqrt N$]\label{rem:notNsqrtN}
A \emph{search} amplifies one marked state from amplitude $N^{-1/2}$ to $\approx1$ and needs $\frac\pi4\sqrt N$ iterations; repeating this for $N$ states would indeed cost $\Theta(N^{3/2})$.
The chain does not do that.
Step $k$ amplifies $\ket{k}$ only to its \emph{prescribed} amplitude $t_k=r_k/\sqrt N$, so by \cref{prop:geometry} it needs about $\frac12 r_k$ iterations ($m_k\approx\tau_k\sqrt{N-k}/2$ for small $\tau_k$), which is $\bigO(1)$ when $r_k=\bigO(1)$.
The cost reaches $\sqrt N$ per step only if $\tau_k=\Omega(1)$, i.e.\ if a constant fraction of the \emph{remaining} weight $W_k$ sits on $\ket{k}$, and this cannot happen for many steps because $W_k$ shrinks geometrically ($\sum_k\tau_k^2\le\ln(1/w)$).
It happens for $\Omega(N)$ steps only for exponentially decaying targets (\cref{prop:tight}), which is why $N^{3/2}$ is the worst case, not the typical case. In the $n=10$ example of \cref{sec:simulation}, eight states cost $35$ iterations in total, against $8\times\frac\pi4\sqrt{1024}\approx200$ for eight full Grover searches.
\end{remark}

\begin{figure}[t]
\centering
\includegraphics[width=0.62\linewidth]{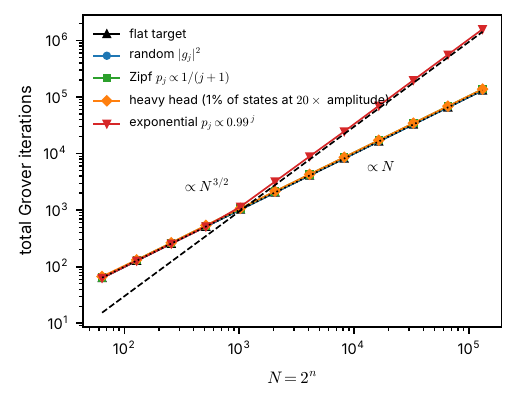}
\caption{Total number of Grover iterations $T$ (standard plus one tuned iteration per step) for full states ($K=N-1$) as a function of $N=2^n$, for five amplitude profiles. Dotted: $\propto N$; dashed: $\propto N^{3/2}$.}
\label{fig:scaling}
\end{figure}

\begin{proposition}[tightness]\label{prop:tight}
For $p_j\propto r_0^{\,j}$ with a constant $0<r_0<1$ and $K=N-1$ one has $T=\Theta(N^{3/2})$.
\end{proposition}
\begin{proof}
Here $\tau_k^2=(1-r_0)/(1-r_0^{N-k})\ge1-r_0$. From \eqref{eq:mk}, $\asin\tau\ge\tau$ and $\theta_k\le\frac{\pi}{2}(N-k)^{-1/2}$ we get $m_k\ge\tau_k\sqrt{N-k}/\pi-3/2$, so $T\ge\frac{2\sqrt{1-r_0}}{3\pi}(N-1)^{3/2}-\frac32N$. The upper bound is \cref{cor:regimes}(a).
\end{proof}
Such targets have amplitudes as small as $r_0^{N/2}$ and are of little practical interest; they show that the exponent $3/2$ in the general bound cannot be improved for this method.
\Cref{fig:scaling} confirms the predictions numerically: the total iteration count is $\approx N$ for flat, random, Zipf-like and heavy-head targets (fitted exponents $\numslopeRandom$ for $N\ge2^{11}$), and the fitted exponent is $\numslopeExp$ for the exponential profile.
The closed-form count agrees with the iteration numbers chosen by the full planner (checked for $n=6,7$), and the bound of \cref{thm:iter} was verified for every non-flat profile and every $N$ shown.

\noindent\textbf{Gate count.} The $\bigO(n^2)$ of \eqref{eq:Ak-cost} is the cost of \emph{one} iteration (it multiplies the number of iterations $T$; it is not the total complexity).
\begin{theorem}[gate count]\label{thm:gates}
\Cref{alg:chain} uses no ancilla and $\bigO\bigl(n^2\,T\bigr)=\bigO\bigl(n^2(K+N\sqrt{\ln(1/w)})\bigr)$ one- and two-qubit gates, plus $\bigO(nK)$ for the final phase alignment. Its depth equals its size up to constants (the iterations are sequential).
\end{theorem}
\begin{proof}
Each iteration contains $A_k$, $A_k^\dagger$ ($\bigO(n^2)$ each by \eqref{eq:Ak-cost}) and two $(n{-}1)$-controlled phase gates ($\bigO(n)$ each), and there are $T$ iterations (\cref{thm:iter}).
\end{proof}

\Cref{tab:compare} puts these numbers next to the known generic constructions.
For a dense generic target the chain is larger than the optimum by a factor $\bigO(n^2)$ (or $\bigO(n^3)$ with the classical control decomposition).

\begin{table}[t]
\centering\small
\caption{Resources of state-preparation methods ($N=2^n$). The numbers for the other methods are quoted from the cited works.}
\label{tab:compare}
\begin{tabular}{@{}>{\raggedright\arraybackslash}p{4.2cm}>{\raggedright\arraybackslash}p{2.7cm}>{\raggedright\arraybackslash}p{6.2cm}@{}}
\toprule
Method & Ancillas & Gates / depth\\
\midrule
Multiplexed rotations \cite{mottonen2005,bergholm2005} & none & $\sim2^{n+1}$ CNOT\\
Plesch--Brukner \cite{plesch2011} & none & $\approx\frac{23}{24}2^n$ CNOT\\
Sun et al.\ \cite{sun2023} & none & depth $\Theta(2^n/n)$\\
Zhang--Li--Yuan \cite{zhang2022} & $\bigO(2^n)$ & depth $\Theta(n)$\\
Grover--Rudolph \cite{grover2002creating} & --- & poly$(n)$ for integrable distributions\\
Sparse states \cite{gleinig2021} & none & $\bigO(nd)$ CNOT for $d$ amplitudes\\
Soklakov--Schack \cite{soklakov2006} & few, measured & oracle calls, approximate (fidelity $1-\lambda$)\\
\textbf{This work} & none & $\bigO\bigl(n^2(K+N\sqrt{\ln(1/w)})\bigr)$, exact; $\bigO(n^2K(1+r))$ for $K$ boosted amplitudes\\
\bottomrule
\end{tabular}
\end{table}

\section{Numerical simulation}\label{sec:simulation}

\paragraph{Setup.}
All results are produced by an exact gate-level state-vector simulator written in NumPy: every gate of the circuits of \cref{sec:method} (controlled $R_y$, controlled $H$, $X$, multi-controlled phase gates) is applied as a $2\times2$ matrix to the controlled index subsets of the $2^n$-dimensional vector; no gate is replaced by its matrix action on the subspace.
The classical planner of \cref{alg:chain} uses the two-dimensional plane model and a grid search for the phases (\cref{app:phases}).
The simulator and the figure/table generator are provided with this paper (Appendix~\ref{app:repro}).
We report $\varepsilon=\min_\gamma\norm{\ket{\psi}-e^{i\gamma}\ket{\Psi_t}}_2$, which does not suffer from cancellation near unit fidelity.

\begin{figure}[t]
\centering
\includegraphics[width=\linewidth]{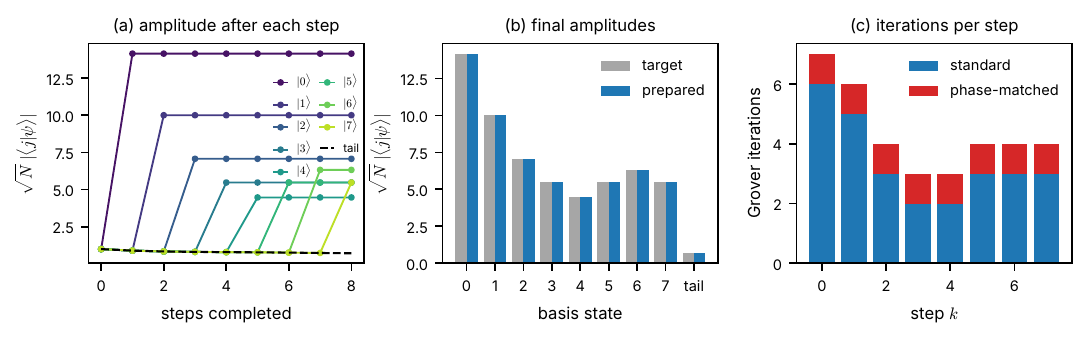}
\caption{$n=10$, $K=8$. (a) $\sqrt N|\langle j|\psi\rangle|$ after each step: the processed states keep their amplitude, the dashed line is the shrinking uniform tail. (b) Final amplitudes against targets. (c) Standard (blue) and phase-matched (red) iterations per step.}
\label{fig:example}
\end{figure}

\paragraph{Example: $n=10$, eight prescribed amplitudes.}
We take
\[
\sqrt N\,(t_0,\dots,t_7)=\bigl(\sqrt{200},\sqrt{100},\sqrt{50},\sqrt{30},\sqrt{20},\sqrt{30},\sqrt{40},\sqrt{30}\bigr)
\]
(amplitudes in units of the uniform amplitude $N^{-1/2}$), so that the remaining $1016$ states carry total weight $524/1024$, i.e.\ $\sqrt N\cdot\sqrt{w/(N-K)}=\numrestAmp$.
\Cref{fig:example} and \cref{tab:example} show the chain: each amplitude, once reached, stays constant while the later steps run (panel a), the final state matches the target (panel b), and the work per step ranges from $3$ to $7$ iterations (panel c); in total $\numitExample$ iterations are used.
The final error is $\varepsilon=\numepsExample$; the tail amplitudes are equal to within $\numrestSpread$ (in units of $N^{-1/2}$) and equal $\numrestAmpSim$ against the target $\numrestAmp$.
In this example the tuned iteration has $\phi_k=\pm\pi$ for most steps, so only the oracle phase $\varphi_k$ is tuned; step $5$ requires both.

\begin{table}[t]
\centering\small
\caption{$n=10$ example. $\tau_k$ is the relative amplitude \eqref{eq:mk}, $m_k$ the number of standard iterations, $(\phi_k,\varphi_k)$ the phases of the tuned iteration (in units of $\pi$), the last two columns the prepared amplitude and its deviation, both in units of $N^{-1/2}$.}
\label{tab:example}
\begin{tabular}{@{}rrrrrrrr@{}}
\toprule
$k$ & $\sqrt N|t_k|$ & $\tau_k$ & $m_k$ & $\phi_k/\pi$ & $\varphi_k/\pi$ & prepared & error\\
\midrule
0 & 14.1421 & 0.4419 & 6 & -1.000 & +0.798 & 14.14214 & $3.1\times10^{-13}$ \\
1 & 10.0000 & 0.3484 & 5 & -1.000 & +0.537 & 10.00000 & $2.4\times10^{-13}$ \\
2 & 7.0711 & 0.2628 & 3 & -1.000 & +0.743 & 7.07107 & $2.1\times10^{-13}$ \\
3 & 5.4772 & 0.2110 & 2 & -1.000 & +0.828 & 5.47723 & $1.9\times10^{-13}$ \\
4 & 4.4721 & 0.1762 & 2 & -1.000 & +0.550 & 4.47214 & $1.7\times10^{-13}$ \\
5 & 5.4772 & 0.2193 & 3 & +0.302 & +0.151 & 5.47723 & $2.2\times10^{-13}$ \\
6 & 6.3246 & 0.2595 & 3 & -1.000 & +0.712 & 6.32456 & $2.9\times10^{-13}$ \\
7 & 5.4772 & 0.2327 & 3 & -1.000 & +0.538 & 5.47723 & $2.8\times10^{-13}$ \\
\bottomrule
\end{tabular}
\end{table}

\begin{figure}[t]
\centering
\includegraphics[width=0.62\linewidth]{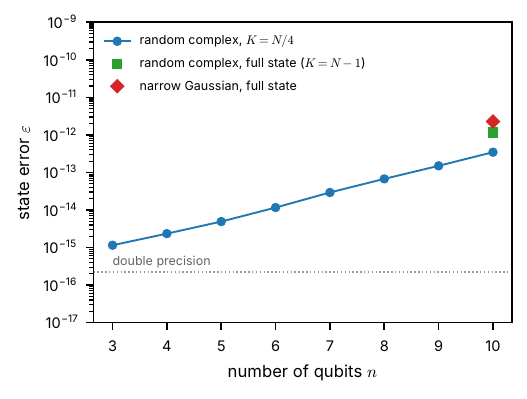}
\caption{State error $\varepsilon$ of the prepared state in the gate-level simulation.}
\label{fig:exactness}
\end{figure}

\paragraph{Exactness across sizes.}
\Cref{fig:exactness} shows $\varepsilon$ for random complex targets with $K=N/4$ and $n=3,\dots,10$, and for two full states at $n=10$ ($K=N-1$): a random complex state ($\numitRandFull$ iterations, $\varepsilon=\numepsRandFull$) and a very narrow Gaussian whose smallest amplitude is $\numgaussMin$ ($\numitGauss$ iterations, $\varepsilon=\numepsGauss$).
All errors are below $\numepsMax$ and grow roughly linearly with the number of steps, as expected for accumulated floating-point rounding.
We stress that in the Gaussian case the amplitudes in the far tail are far below the achieved \emph{absolute} accuracy; the claim is that the state vector is reproduced with error $\varepsilon$, not that each tiny amplitude is reproduced with small relative error.
The planner uses the tail weights $W_k$ from a reversed cumulative sum, not a recursion; an earlier version that tracked the remaining norm by recursion lost the far-tail amplitudes of such targets.

\paragraph{Resource counts.}
For $n=10$, the largest $A_k$ has $\nummaxRy$ rotations, $\nummaxH$ Hadamards in at most $10$ blocks and at most $\nummaxCtrl$ controls on any gate ($64$ gates with the $X$ layer), in agreement with \cref{lem:suffix}.
We do not report transpiled CNOT counts here; they depend on the multi-controlled-gate decomposition (\cref{sec:complexity}).
A Qiskit \cite{qiskit2024} builder for the same circuits (standard controlled gates, \texttt{MCPhaseGate}) is included in the ancillary files; all numerical results reported here were obtained with the NumPy simulator.

\section{Properties and potential advantages}\label{sec:properties}

\begin{enumerate}
\item \textbf{Analytic, training-free construction.} All gate parameters are computed classically from the targets by $2\times2$ matrix algebra and a one-dimensional scan for the phases. There is no variational optimisation and therefore no barren-plateau problem \cite{mcclean2018}. This is an advantage over variational state loaders, not over other analytic methods, which share it.
\item \textbf{Loop-structured program.} Two parametrised modules and a classical controller (\cref{sec:method}) describe the whole preparation in $\bigO(n^2+K)$ numbers, and the iteration count of each step is a runtime loop bound. This reduces program size and compilation effort and fits architectures with classical control flow; the executed depth is not reduced.
\item \textbf{Exact truncation and incremental extension.} By \cref{cor:truncation}, every prefix of the chain is a valid normalised state of the same family, with the first $k$ amplitudes exact. Steps can be appended later without redoing earlier ones (up to one diagonal phase layer of $\bigO(kn)$ gates that re-aligns the processed components with the new tail phase). Truncating a multiplexed-rotation tree yields only an approximation.
\item \textbf{Shallow stages.} Each stage has depth $\bigO(n^2)$ independent of $N$ and uses one fixed register without ancillas; the total depth, however, is $\tbigO(N)$ for dense targets.
\item \textbf{Favourable regime: few boosted amplitudes.} For $K$ amplitudes boosted over a uniform background by factors at most $r$, the number of iterations is $\bigO(K(1+r))$, independent of $N$, and the gate count $\bigO(n^2K(1+r))$ is polylogarithmic in $N$ (\cref{cor:regimes}b), with no classical data table. Whether a different exact method is cheaper in this regime has not been established here (\cref{sec:limitations}).
\item \textbf{Different structure from tree methods.} The chain proceeds along the basis index and edits one basis state per step, whereas multiplexed-rotation trees proceed along the bit index and refine whole subtrees.
\end{enumerate}

\section{Limitations and open problems}\label{sec:limitations}

\paragraph{No asymptotic gain for generic dense states.}
Within its family, the method needs $\Theta(N)$ iterations of cost $\bigO(n^2)$ for dense targets, which exceeds the $\Theta(N)$ gate count of the best generic constructions by a factor polynomial in $n$, and it has no parallelism. We therefore do not propose it as a replacement for them.
For the favourable regime in item~5 above, direct constructions that combine a short exact preparation of the $K$ head amplitudes with a uniform-range tail \cite{shukla2024} may well match or beat it; a systematic comparison is open.

\paragraph{Scope of the target family.}
The prescribed amplitudes sit on the first $K$ basis states and the tail is uniform; other index sets require a basis relabelling.
Amplitudes that are exactly zero are not supported (a tiny value can be used). The tail cannot be non-uniform.

\paragraph{White-box setting.}
The algorithm knows $k$ and the classical amplitudes and builds $A_k$ from $k$.
A black-box version, where the targets are specified through an oracle and the reflection about the remaining space has to be implemented without knowing the processed set, is open; note that black-box state preparation has other routes \cite{laneve2023,giovannetti2008}.

\paragraph{Controls and precision.}
The $\bigO(n^2)$ bound relies on linear-size multi-controlled gates; with the classical $\bigO(c^2)$ decomposition one more factor $n$ appears. The classical planner currently uses a grid search for the phases; a closed-form solution would remove this overhead. Numerical conditioning for very small amplitudes was handled by the choice of planner but has not been analysed.

\paragraph{Hardware.}
We present no hardware experiments, and the simulations are limited to $n\le10$.

\section{Outlook and potential applications}\label{sec:outlook}

The following uses are prospective; we have not benchmarked them.
\begin{itemize}
\item \textbf{Prior-informed search.}
Grover search with a non-uniform initial amplitude distribution \cite{biron1998} needs a state-preparation step. When a few candidates have a higher prior than the rest, the initial state is exactly of the form \eqref{eq:target}, and \cref{cor:regimes}(b) gives an iteration count that does not grow with $N$ (and a gate count polylogarithmic in $N$).
\item \textbf{Heavy-head distributions.}
Zipf-like or hot-spot categorical distributions, loaded for amplitude estimation or Monte-Carlo subroutines \cite{stamatopoulos2020}, have a few dominant entries over a flat background; flattening the tail is then an approximation whose error can be controlled.
\item \textbf{Anytime state preparation.}
Because every prefix is exact (\cref{cor:truncation}), one can decide at run time how many entries to refine, for instance under a gate or depth budget.
\item \textbf{Classically controlled architectures.}
The loop-structured form fits dynamic-circuit platforms where a classical controller streams parameters to two fixed modules.
\item \textbf{Other starting states.}
The chain only needs reflections about the successive uniform states. For initial states with cheap reflections the same idea could edit selected amplitudes of an existing state.
\item \textbf{Teaching and benchmarking.}
The method shows in a small circuit how phase-matched amplitude amplification gives exact amplitudes.
\end{itemize}

\section{Conclusion}
We described a sequential state-preparation method based on Grover-type iterations in nested subspaces, solved the construction of the required reflections with an explicit $\bigO(n^2)$-gate circuit, made each step exact by one phase-matched iteration, and analysed its cost: $T\le K+\frac\pi4N\sqrt{\ln(1/w)}$ iterations, tight in the worst case, and independent of $N$ (in iterations) for a few boosted amplitudes.
The method is deterministic, ancilla-free, exactly truncatable and loop-structured; it is not asymptotically better than the optimal generic constructions, and its value will be decided in the structured regimes identified above.

\appendix
\section{Solving for the two phases}\label{app:phases}
We use the notation of the proof of \cref{prop:tuning}. For $\chi=\psi(a)$ the $\ket{k}$ component of $Q_k(\phi,\varphi)\chi=R_k(\phi)S_k(\varphi)\chi$ is, with $s=\sin\theta_k$, $c=\cos\theta_k$ and $y=1-e^{i\phi}$,
\begin{equation}\label{eq:uv}
e^{i\varphi}u-v,\qquad u=\sin a\,(1-y\,s^2),\quad v=y\,s\,c\cos a.
\end{equation}
For a target modulus $\tau$ choose $\phi$ with $\bigl||u|-|v|\bigr|\le\tau\le|u|+|v|$ and set
\begin{equation}\label{eq:phi-solution}
\varphi=\arg v-\arg u\pm\arccos\frac{|u|^2+|v|^2-\tau^2}{2|u||v|}.
\end{equation}
\Cref{prop:tuning} guarantees that feasible $\phi$ exist for the rule \eqref{eq:mk}.
Among feasible $\phi$ (scanned on a grid) the implementation takes the one for which the argument of the arccosine is closest to $0$, which avoids the square-root loss of precision near $\pm1$.
The state after the step is $\beta\ket{s_{k+1}}+\alpha\ket{k}$ with $|\alpha|=\tau$; the planner multiplies the complex coefficient $c_k$ of the active part by $\beta$ and records $c_k\alpha$, which determines the final alignment phases $\delta_j$ of \cref{alg:chain}.

\section{Reproducibility and code}\label{app:repro}
The ancillary files contain the NumPy gate-level simulator (\texttt{mirror\_chain.py}), the planner and a Qiskit circuit builder (\texttt{mirror\_chain\_general.py}), and \texttt{paper/make\_figures.py}, which regenerates every figure, table and number of this paper.

\setlength{\bibsep}{2pt}
\bibliographystyle{unsrtnat}
\bibliography{refs}

\end{document}